# From Cyber Compromise to Enterprise Consequence: An Integrative Review and Research Agenda for Cyberattack Impact Forecasting

**Sahibjot Chandla[1] and Tahereh Hasani[2,*]**

[1] Nexus Lab for Business and Technology, University of Guelph, Guelph, Ontario, Canada

[2] Department of Management, Gordon S. Lang School of Business and Economics, University of Guelph, Guelph, Ontario, Canada

* Corresponding author: Tahereh Hasani (Tahereh.hasani@gmail.com)

## Abstract

Cyberattacks can disrupt organizational functions, damage stakeholder relationships and impose losses on organizations whose own systems remain uncompromised. Technical severity alone is therefore an inadequate basis for anticipating enterprise harm. This systematic integrative review examines 231 primary studies published between January 2015 and August 2026 to explain how technical compromise develops into organizational and cross-organizational consequences.

The synthesis identifies functional dependence, criticality and substitutability as conditions that shape the translation of compromise into harm. Response and recovery capabilities may modify the magnitude and duration of consequences. Confidentiality breaches can affect stakeholders without prolonged operational disruption, while organizational dependencies may transmit disruption independently of malicious activity. We integrate these mechanisms into a process framework that distinguishes technical restoration from functional recovery and adaptation. The framework also separates retrospective assessment and scenario analysis from forecasting and decision support. Credible forecasting requires a defined outcome and horizon, information available at prediction time, explicit treatment of uncertainty and validation against the specified consequence. The review identifies priorities for linking technical evidence to organizational outcomes and evaluating forecast-informed decisions. The framework is conceptual; its complete set of pathways remains to be empirically validated.

# Introduction

The organizational significance of a cyberattack depends on what the compromised systems enable. Business-impact models relate technical resources and services to organizational activities (Alves et al. 2023). Incident evidence, however, reveals considerable variation in the translation of technical outages into functional disruption. A radiation oncology department continued selected treatments through contingency procedures despite losing its oncology information system (Oliver et al. 2022). An attack on a banking technology provider disrupted payments at connected banks whose own systems were not compromised (Kotidis and Schreft 2025). The cases illustrate two reasons why technical severity is an incomplete indicator of enterprise harm: organizations differ in their capacity to maintain functions, and disruption can travel through dependencies beyond the initial target.

Existing reviews identify financial, operational, reputational, legal, customer and recovery consequences, along with methods for measuring them across different time horizons (Li et al. 2023; Liu and Babar 2026). Complementary work reviews cyber resilience, risk modeling and impact quantification (Sepúlveda Estay et al. 2020; He et al. 2024; Adekoya et al. 2025; Sampson et al. 2026). An unresolved problem concerns the relationships among these consequences: how harm develops after compromise, why comparable technical events produce different organizational outcomes, and what the evidence permits researchers to forecast.

The final synthesis corpus comprises 231 primary studies published from January 2015 through the August 2026 search period. Studies qualified for inclusion when an actual or modeled cyber compromise was followed by a meaningful downstream consequence. Detection or vulnerability identification alone did not qualify. Three research questions guide the synthesis: (1) How does cyber compromise develop into enterprise and cross-organizational consequences? (2) Which organizational and technical conditions increase, decrease or redirect these consequences, and how does study design affect what can be observed? (3) What does the evidence imply for developing and validating credible cyberattack-consequence forecasts for organizational decisions?

The review develops an account of consequence translation grounded in functional dependence, criticality and substitutability. It connects this account to organizational resilience and interorganizational dependence, distinguishing the restoration of technology from the recovery of functions and subsequent adaptation. These distinctions inform a set of requirements for consequence forecasting in which predictive validity and decision usefulness are evaluated separately. The resulting framework treats cyberattack impact as a conditional organizational process, with explicit limits on what can be inferred from technical severity.

# Conceptual Foundations and Review Positioning

## Technical Compromise and Organizational Consequence

We distinguish four analytical levels. Technical compromise refers to a realized loss or alteration of confidentiality, integrity, availability or control over a cyber-physical resource. Functional disruption occurs when that state interferes with a task, process, service, mission or physical operation. Organizational consequences are the resulting operational, financial, physical, safety, workforce, stakeholder or recovery effects. Some confidentiality-related consequences may arise through stakeholder appraisal without prior functional disruption. Cross-organizational consequences extend beyond the focal organization through relationships with other actors or shared infrastructure.

Organizational losses depend on reliance on affected systems and the availability of alternative resources or processes (Musman and Temin 2015; Alves et al. 2023). Operational disruption is only one route to harm. Disclosure of a confidentiality breach may provoke an investor response to newly available information (Rasoulian et al. 2023), even if prolonged interruption of operations is absent.

These distinctions have methodological implications. Retrospective assessment examines consequences of incidents that have occurred; scenario analysis estimates outcomes conditional on specified assumptions. Forecasting predicts a future outcome using information available at the time of prediction. Decision-support methods evaluate possible responses. Each analytical task has distinct evidentiary requirements.

## Enterprise Ecosystems and Interdependence

Following Adner (2017), we use ecosystem to refer to interdependent actors and activities required to deliver a focal value proposition. Our review examines how cyberattack consequences can travel through these dependencies. Welburn and Strong (2022) distinguish disruption transmitted through organizational relationships from failures arising through shared exposure. In banking, an attack on a third-party technology provider disrupted payments and liquidity at connected banks without compromising their systems (Kotidis and Schreft 2025). Recovery can likewise depend on coordination with external partners (Pergande et al. 2025). These distinctions make organizational relationships a substantive part of consequence analysis.

## Organizational Resilience and Consequence Development Over Time

Duchek (2020) conceptualizes organizational resilience as a capability encompassing anticipation, coping and adaptation. We examine anticipation only insofar as it changes consequences after compromise. The presence of a formal plan or resource is analytically distinct from the capacity to mobilize it under disruption. Incident evidence illustrates how temporary workarounds and coordination may sustain activity even while technical systems remain unavailable (Oliver et al. 2022; Holmström and Große 2025).

Technical restoration, the return of services or production, and the repair of external relationships may follow different timelines. Organizations may also revise their processes, technology or capabilities after an incident (Pergande et al. 2025). Such changes suggest adaptation, but their protective value during a subsequent comparable attack requires separate evidence.

## Positioning Against Existing Reviews

Table 1 compares six prior reviews that inform conceptual positioning but are outside the primary-study corpus. Prior work already examines multidimensional impacts, risk assessment, resilience, systemic exposure and stakeholder responses. The distinct focus here is a process account that links technical compromise to functional and enterprise consequences, specifies when these links may fail, and separates the evidentiary requirements for assessment, forecasting and decision support.

**Table 1. Positioning against six relevant prior reviews.**

| Prior review | Scope and contribution | Comparison with this review |
| --- | --- | --- |
| Sepúlveda Estay et al. (2020) | Reviews cyber-resilience assessment frameworks across industries, including methods and decision influence. | Organizes around resilience frameworks rather than how compromised systems develop into downstream organizational consequences. |
| Li et al. (2023) | Reviews business impacts and methods for measuring them; identifies 50 impacts and 14 measurement approaches. | Organizes impacts and measurement methods rather than the links between compromise, function, consequence, and recovery. |
| He et al. (2024) | Reviews cyber-risk prediction, modeling, insurance and management across disciplines, including the sequence of stakeholder responses. | The present review focuses specifically on post-compromise functional translation, consequence trajectories and validation at the organizational outcome level. |
| Adekoya et al. (2025) | Examines cyber-impact quantification in digital financial services, including data sources and machine-learning methods. | Focuses on sector-specific measurement rather than consequence development and recovery across sectors. |
| Liu and Babar (2026) | Reviews corporate cybersecurity determinants and six categories of breach consequence across 203 empirical studies. | Focuses on corporate cyber risk and breach consequences rather than the wider process involving functional, physical, cross-organizational, recovery, and forecasting evidence. |
| Sampson et al. (2026) | Compares risk-assessment approaches by data needs, measurement feasibility, decision use, and combinations of methods. | Shows that broad methods and mixed approaches already exist; this review asks what must be observed and validated after compromise. |

# Review Method

## Review Design and Scope

The review combines systematic study selection with an integrative synthesis, drawing on guidance for evidence-informed management research (Tranfield et al. 2003). Differences in research design, unit of analysis and consequence measurement precluded a meaningful pooled effect estimate. PRISMA 2020 guides the reporting of identification, screening and inclusion (Page et al. 2021). The synthesis is organized around concepts and relationships across studies, following Webster and Watson (2002).

Eligible publications were English-language, peer-reviewed journal articles or full IEEE or ACM conference papers published from January 2015 to the August 2026 searches. Other conference formats and non-primary publications were excluded from the primary corpus; relevant reviews were retained separately for conceptual positioning and retrieval. Eligibility required a substantive consequence following actual or modeled cyber compromise. The term ‘forecast’ was not a prerequisite: retrospective assessments, scenarios, forecasts and decision-support studies qualified when they examined downstream consequences. These analytical approaches were distinguished during synthesis. Eligible outcomes encompassed financial losses, operational disruption, recovery, systemic effects, physical or mission impacts, stakeholder and market reactions, insurance losses and effects on other organizations.

## Search and Study Selection

Six databases were searched: IEEE Xplore on 30 July 2026, and Web of Science Core Collection, ACM Digital Library, ScienceDirect, Springer Nature Link and Business Source Complete on 5 August 2026. Three search streams covered AI/simulation and cyber-risk assessment, attack-specific organizational impacts, and enterprise consequence forecasting. The earlier reconstruction recorded 51 export files and checksum comparisons; the underlying export files and database-specific search strings were not available for reinspection in the present audit. The August 31, 2026 review report documents 10,276 exported records. Unfiltered IEEE result counts were not recorded in the original query log. Scopus was unavailable, and ScienceDirect and Springer searches required shortened queries. Google Scholar and retained review papers supported retrieval and citation searching, but their incremental contribution to the primary-study queue is not separately established.

Of 10,276 exported records, 2,212 initial duplicates were removed, leaving 8,064 unique records. Pre-screening removed 1,921 records (30 outside the publication period, 1,832 ineligible by type or source, and 59 background reviews), leaving 6,143 title/abstract records. The recorded decisions were 272 Include, 29 Maybe and 5,842 Exclude. One late duplicate was removed from the 301 records advanced to full text, leaving 300 unique reports sought. The August 31 review report documents seven reports not retrieved, 293 assessed, 61 excluded and 232 originally included. The earlier reconstruction classifies seven exclusions as publication source or format and 54 as other eligibility reasons. The row-level exclusion log was not available for reinspection.

At archive reconciliation, one historically included record (U04158) was withheld from the final synthesis because its full text was unavailable in the November 30 archive and its eligibility and coding could not be reassessed. This is a subsequent documentation-based restriction, not a retrospective change to the original screening decision. The resulting corpus comprises 231 records with corresponding archived PDFs (Figure 1). All descriptive distributions were recalculated from the September 2 extraction table restricted to those 231 records. Bibliographic reconciliation establishes document identity, not independent eligibility or coding validity.

## Data Extraction and Quality Appraisal

The original reviewer used a structured extraction form with 32 fields covering bibliographic identity, study context and design, attack characteristics, assessment methods, consequence measures and time horizons. The form also recorded validation, decision support, key findings, recovery and resilience, limitations and future research. Unreported information was coded as missing. Method and consequence categories allowed multiple assignments per study; standardized sector and primary attack categories allowed one assignment each. The specific AI/ML method family was distinguished from the broader indicator of AI, machine learning or search techniques.

The original reviewer applied a seven-domain appraisal rubric addressing objective and scope fit, design appropriateness, data transparency, method reproducibility, validation, explicit organizational impact, and limitations or uncertainty. Domains were scored from zero to two, with a maximum total of 14. The rubric defined high (12–14), moderate (8–11) and low (0–7) ratings; ratings did not determine eligibility. Individual appraisal records were not recovered, so a quality-score distribution for the final corpus cannot be reported or used as a quantitative weighting scheme. A high aggregate score would not, in itself, establish causal validity or external predictive performance.

Screening decisions were recorded by one reviewer with AI assistance. The August 31 review report documents a prepared 615-record sample for independent calibration, but no completed second-reviewer decisions or disagreement-resolution record was recovered. Inter-reviewer agreement cannot be reported. Of the 65 works cited in the manuscript, 54 have matching records and archived full texts in the final corpus; the remaining 11 provide contextual or methodological material. Targeted passage checks in 12 archived studies examined selected claims about continuity, cross-organizational consequences, recovery and forecast validation. These checks do not independently establish eligibility or coding validity across the corpus.

**Figure 1. PRISMA 2020-based selection flow with subsequent archive reconciliation.**

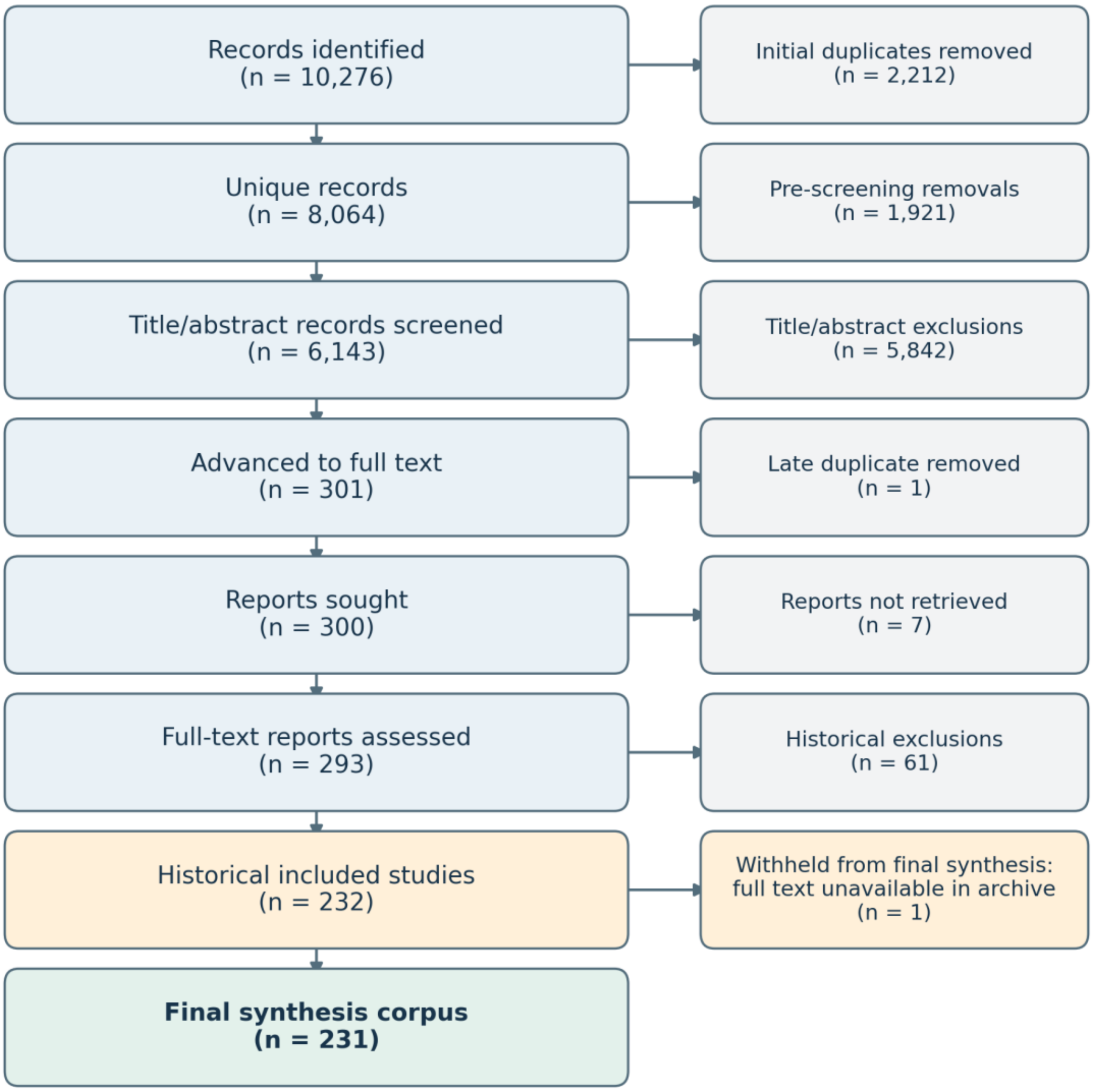

Historical selection counts are retained; the final corpus excludes one previously included record at archive reconciliation, not at original screening.

## Evidence Synthesis and Framework Development

The original synthesis grouped studies by publication year, sector, attack category, method, consequence domain, AI use and appraisal score. Five analytical themes guided comparisons of outcomes, evidence types, findings and validation conditions. Contrasts across themes informed the identification of candidate mechanisms and boundary conditions. The earlier reconstruction refers to study-level argument assignments, but the separate routing file was not recovered. Thematic assignments are interpretive; a study of a single financial outcome, for example, cannot establish the multidimensional character of enterprise harm simply by being assigned to that theme.

Observed incidents, observational and experimental studies, simulations and conceptual or scenario-based assessments warrant different inferences. Incident evidence can establish that a pathway occurred in a particular setting; a simulation establishes conditional behavior within its assumptions. Related studies and shared incidents were noted where identifiable. The framework integrates recurring relationships and counterexamples without assuming statistical independence or a universally valid causal sequence. The reference crosswalk and targeted source checks provide partial traceability in the absence of the original study-level routing file.

## Mapping the Evidence Base

Of the 231 studies, 120 (51.9%) were published from 2024 through the August 2026 search date: 35 in 2024, 59 in 2025 and 26 in the partial 2026 period. Cross-sector or general-enterprise studies account for 119 (51.5%), industrial/manufacturing/OT for 36 (15.6%), energy and utilities for 18 (7.8%), healthcare and transportation for 14 (6.1%) each, and finance/insurance for 13 (5.6%). General-enterprise classification does not imply cross-sector validation. Mixed or other attacks account for 92 (39.8%), data breaches 49 (21.2%), ransomware 44 (19.0%) and cyber-physical/OT attacks 30 (13.0%). These distributions describe the emphasis of the coded literature, not the frequency or severity of actual incidents.

Method families are multi-label. Quantitative impact/risk assessment appears in 77 (33.3%) studies, simulation/scenario modeling in 72 (31.2%), statistical/econometric analysis in 54 (23.4%), qualitative/case-based analysis in 24 (10.4%), AI/ML methods in 17 (7.4%), probabilistic/actuarial modeling in 15 (6.5%), optimization/decision analysis in 14 (6.1%) and graph/network/fault modeling in 10 (4.3%). Eighteen studies (7.8%) have a specified AI/ML/search technique, including one Monte Carlo Tree Search study classified under optimization and simulation. The counts are based on the recovered extraction codes and have not been independently recoded.

The coded consequence domains overlap. Financial/economic loss appears in 102 (44.2%) studies, recovery/resilience in 95 (41.1%), operational/service disruption in 92 (39.8%), physical/safety/human and data/privacy/legal consequences in 53 (22.9%) each, and reputation/trust/market consequences in 52 (22.5%). Mission/decision impacts appear in 50 (21.6%), cascading/systemic effects in 26 (11.3%), supply-chain/cross-organizational effects in 16 (6.9%) and other organizational consequences in 12 (5.2%). The codes indicate research coverage rather than comparable measurements or causal links. The synthesis examines the relationships between initial compromise, downstream consequences and recovery, and identifies where the evidence remains incomplete.

## From Technical Compromise to Enterprise Consequences

Compromised systems matter to the extent that organizational functions depend on them. Substitutability and the capacity to respond help explain why technical losses of comparable severity may produce different patterns of disruption (Musman and Temin 2015; Oliver et al. 2022; Alves et al. 2023). Attack characteristics may affect this relationship, but their importance varies with the outcome and context under examination.

In an analysis of 55 ransomware cases, Yuryna Connolly et al. (2020) found no significant relationship between the mode of ransomware spread and their measure of attack severity; organizational sector and security posture were associated with severity. Process modeling by Musman and Temin (2015) illustrates a complementary mechanism: compromise may have no mission impact if the affected resource is not required at the time or a substitute is available. Cyber-physical simulations demonstrate sensitivity to attack actions and timing in wastewater systems (Jawad and Jaskolka 2023), while power-grid models examine cascading physical disruptions, including electrical load loss (Rajkumar et al. 2023).

Availability and integrity compromises can interrupt services, tasks or physical processes that rely on the affected system (Musman and Temin 2015; Jawad and Jaskolka 2023). Disclosure of sensitive information creates a separate route to stakeholder and market consequences, for which prolonged operational disruption need not be a prerequisite (Kamiya et al. 2021; Wang et al. 2025). The strength of evidence for each pathway depends on the study design. Power-grid models, for instance, demonstrate conditional cascading failures; they cannot establish their observed frequency or realized enterprise losses (Chen et al. 2020; Rajkumar et al. 2023).

## Propagation Through Assets, Processes and Interorganizational Dependencies

Hospital and municipal ransomware incidents show how service continuity can coexist with severe digital disruption. Manual procedures, paper records and prioritization sustained selected services, although others were delayed or curtailed (Oliver et al. 2022; Abbou et al. 2024; Holmström and Große 2025). Process models examine analogous relationships through the timing of resource requirements, available substitutes and the dependencies linking technical resources to business processes (Musman and Temin 2015; Alves et al. 2023). The number of compromised systems therefore is insufficient to assess organizational harm unless their functional roles are specified.

Three forms of propagation warrant separate treatment. Attack propagation concerns the spread of malicious activity across technical systems. Functional propagation concerns the services, tasks or physical processes that fail as a result. Consequence propagation encompasses the downstream effects of these disruptions. Models of compromised business processes and physical operations address different links in this chain (Raptaki et al. 2025; Herttuainen et al. 2026). Validation at one link does not establish validity at the next: electrical load loss or changes in a physical process do not establish financial loss, reputational damage or recovery time (Chen et al. 2020; Machaka et al. 2025).

Propagation of consequences does not require propagation of the attack itself. Following a regional hospital ransomware incident, unaffected emergency departments experienced additional demand as patients were redirected (Dameff et al. 2023). A shared technology provider's outage disrupted payments and contributed to liquidity shortages across connected banks; operational and liquidity measures helped contain the disruption (Kotidis and Schreft 2025). These cases concern transmission through identifiable relationships. Common exposure and statistical dependence among losses should be distinguished from such transmission (Eling and Jung 2018; Welburn and Strong 2022).

## Organizational Exposure and Consequence Amplification

The evidence does not support a uniform relationship between organizational characteristics and severity. In the ransomware cases examined by Yuryna Connolly et al. (2020), organization size and the mode of spread were not significantly associated with the study's severity measure, whereas sector and security posture were. Eling et al. (2022) found that the relationship between firm revenue and loss varied with loss magnitude. Market reactions to breach disclosures likewise vary with breach characteristics, available resources and the period examined (Rasoulian et al. 2023; Charoen and Khern-am-nuai 2025). These findings favor consequence-specific accounts of exposure over a general organizational severity multiplier.

The protective value of redundancy, backups and recovery capability depends on whether they can be mobilized under incident conditions. Ransomware case evidence documents continuity through paper records, alternative communications, staff reassignment and temporary workarounds; existing plans were not always adequate for prolonged digital outages (Mott et al. 2024; van Boven et al. 2024). In a supply-chain case, recovery relied on usable backups, outside expertise and temporary manual processes (Pergande et al. 2025). The distinction is between possessing resources and being able to deploy them when a specific function is impaired.

## Multidimensional Enterprise Consequences

A single measure rarely captures the range of harm documented in incident research. Interviews with victims of computer misuse and affected small and medium-sized businesses identified financial loss, operational interruption, psychological and health effects, loss of digital possessions and reputational harm. Several consequences could arise from the same incident (Button et al. 2021).

Monetary models offer a common unit for comparing selected losses. Erola et al. (2022) represent potential losses as probability distributions; Slapničar and Joshi (2026) estimate financial impacts using downtime, customer losses, response costs and regulatory penalties. Such models can support prioritization, but monetary aggregation depends on which harms are included and the assumptions used to value them.

The distinction between estimated and observed loss is equally important. Portela et al. (2023) estimated hospital costs using assumed proportions and durations of lost activity because actual inactivity data were not publicly available. Other studies target physical rather than financial outcomes: Chen et al. (2020) simulate electrical load loss, and Jayaratne et al. (2026) examine collision severity and injury risk in connected-vehicle simulations.

These outcomes cannot be treated as interchangeable indicators of enterprise impact. Research on customer responses links perceived breach severity to risk perceptions and continued service-use intentions, with responses varying by breach characteristics and organizational communication (Aivazpour et al. 2022; Nikkhah and Grover 2024). Avery (2021) found some negative profitability effects in a matched sample of breached firms, but no consistent overall performance difference during the first four quarters after disclosure. Customer perceptions, reputation, market valuation and accounting performance require distinct measures and observation periods.

Composite severity scores introduce a further measurement problem. Hassan et al. (2026) weight financial loss, operational impact, reputational damage and response time to construct an incident severity label, reporting high predictive accuracy on a synthetic football-sector dataset. This establishes performance against the constructed label under the study conditions. It does not establish commensurability among the constituent harms or predictive validity for observed incidents. Such scores may still support prioritization if the choice of components and weights is explicit.

## Response, Recovery and Adaptation

Recovery after a cyberattack need not proceed uniformly across organizational functions. Hospital ransomware cases document different restoration timelines for individual services (Abbou et al. 2024). Municipal employees maintained selected activities through paper records and alternative communications while digital systems remained unavailable (Holmström and Große 2025). Banks similarly used alternative payment procedures while a technology provider restored normal services (Kotidis and Schreft 2025). Continuity during disruption, technical restoration and functional recovery are distinct outcomes; their timing should be measured separately.

Post-incident adaptation extends beyond restoration. Hospitals revised downtime procedures, access controls, training and backup exercises (van Boven et al. 2024); a manufacturing supply-chain case documented changes to access controls, infrastructure and network separation (Pergande et al. 2025). Neither study followed a subsequent comparable attack, so the effectiveness of these changes remains untested in that setting. Recovery also depends on external providers, suppliers and customers. Banking and supply-chain cases document coordination with these parties, whereas systemic disruption models examine transmission more directly than collective recovery over time (Welburn and Strong 2022; Kotidis and Schreft 2025; Pergande et al. 2025).

## Forecasting and Decision Support Across the Process

Retrospective assessment estimates or explains consequences of past incidents. Scenario analysis examines outcomes conditional on specified attack conditions. Forecasting predicts an outcome using information available before it occurs, whereas optimization evaluates actions against defined objectives and constraints (Abhishta et al. 2017; Alves et al. 2023; Zängerle and Schiereck 2023; Pal et al. 2024). Automated computation or probabilistic representation alone does not make an analysis predictive.

Each method observes a different part of consequence development. Process mining identifies dependencies in recorded business activities but may miss work outside event logs (Raptaki et al. 2025). Cyber-physical models examine technical and physical changes; incident studies illuminate workarounds and decisions under disruption. Actuarial models estimate statistical dependence among losses (Eling and Jung 2018). The scope of validation is consequential: an accurate representation of physical disruption cannot establish the accuracy of financial estimates or stakeholder responses, and a model's performance against a constructed severity score cannot establish that score's validity as organizational harm (Huang et al. 2018; Hassan et al. 2026). Historical predictive relationships may also deteriorate as cyber risks change (Zängerle and Schiereck 2023).

A prediction does not determine the appropriate response. Optimization and incident-response models examine choices under resource, cost and organizational constraints (Pal et al. 2024; Jaber et al. 2025). The literature suggests a modular approach: structural models represent attack paths and dependencies, consequence models estimate particular outcomes, and recovery models describe their evolution. Forecasts estimate future outcomes, while decision-support methods compare possible responses (Zängerle and Schiereck 2023; Tsuji et al. 2025; Herttuainen et al. 2026; Xin et al. 2026). Within the reviewed corpus, we have not identified a study that externally validates the complete process from technical compromise to organizational and cross-organizational consequences, recovery, forecasting and decision-making.

## An Integrative Process Framework

The process-oriented synthesis indicates that cyberattack consequences depend on functional reliance, available resources, stakeholder responses, interorganizational relationships and recovery. Figure 2 integrates these findings into a conditional framework. Its pathways represent relationships suggested by heterogeneous evidence, not a single empirically established causal sequence that every incident follows.

Figure 2 distinguishes two principal pathways. Availability and integrity compromises affect the services, tasks or physical processes that depend on affected resources. Functional criticality, alternatives and response capacity condition the resulting enterprise consequences, which may extend through external dependencies. A confidentiality compromise may instead lead to stakeholder appraisal after disclosure, without an operational outage. Response, recovery and adaptation can modify these pathways over time. Assessment, scenario analysis, forecasting, validation and decision support sit outside the consequence process: they are analytical functions used to examine or manage it.

**Figure 2. Review-Derived Framework Linking Technical Cyber Compromise to Enterprise and Cross-Organizational Consequences**

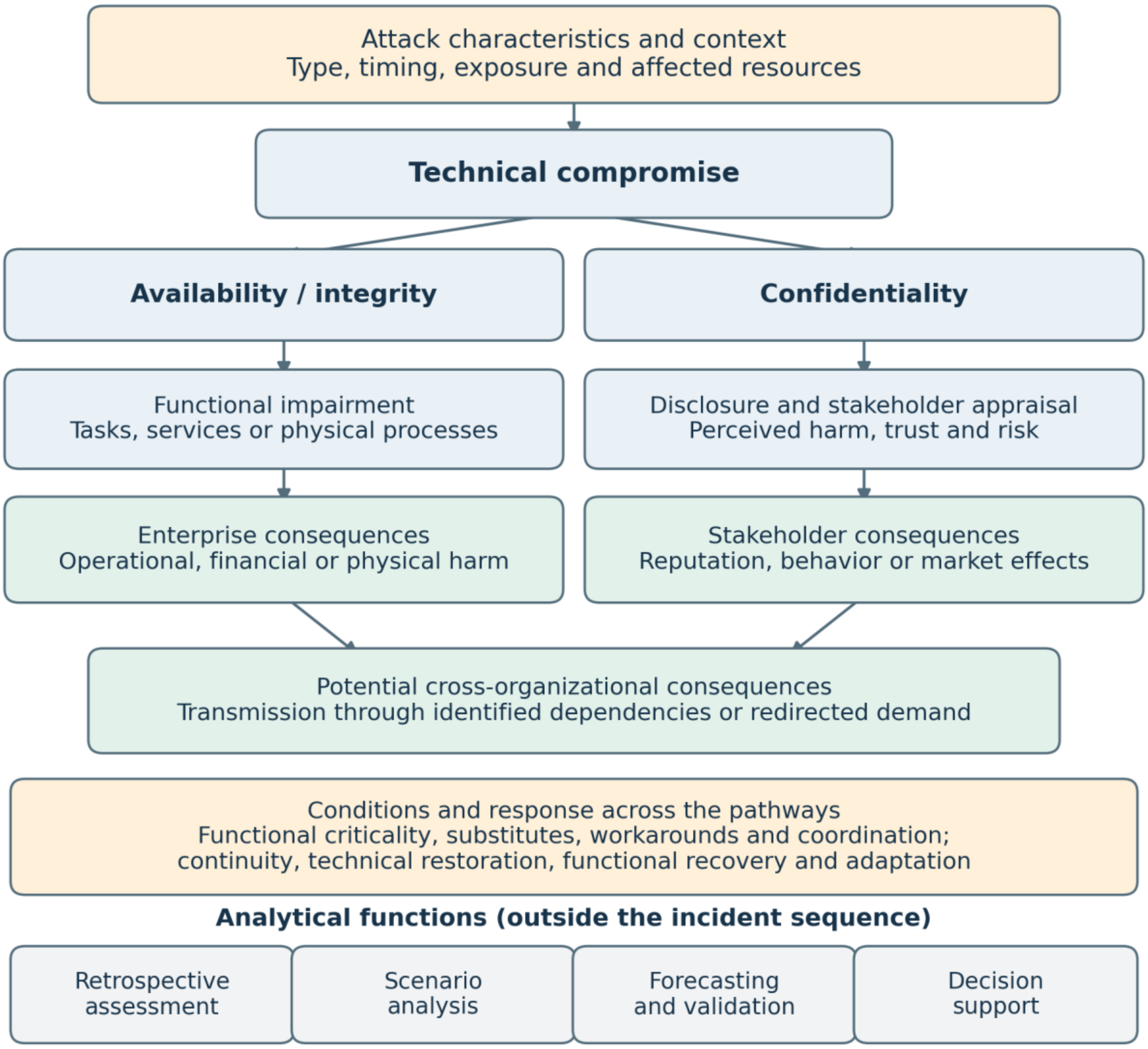

## Core Consequence Process

Functional dependence is the link between compromised resources and impaired operations. Process models show that compromise may have little or no operational effect if a resource is not required or a substitute is available (Musman and Temin 2015). Hospital and municipal ransomware cases document continuity through manual procedures and the prioritization of essential services during digital outages (Abbou et al. 2024; Holmström and Große 2025). Cyber-physical models can capture unsafe equipment operation, but these physical endpoints do not establish financial or reputational loss (Hahn et al. 2025).

The confidentiality pathway involves stakeholder appraisal. In business-to-business relationships, perceived vulnerability to data breaches is associated with buyer trust, dissatisfaction, switching intentions and brand reputation (Swani et al. 2024). Investor reactions may depend on prior reputation and breach response (Gwebu et al. 2018). The cross-organizational pathway concerns effects beyond the focal organization: hospital patient redirection and provider-related banking disruption offer observed examples (Dameff et al. 2023; Kotidis and Schreft 2025). Response and recovery may influence the magnitude and duration of such consequences.

## Translation and Amplification Mechanisms

Reliance on a compromised system explains whether a function is exposed; the availability and usability of resources help explain how the resulting disruption develops. Workarounds, backup arrangements, staffing, recovery options and external coordination may attenuate particular consequences, depending on the affected function and the duration of disruption (Heath et al. 2020; Oliver et al. 2022; Pergande et al. 2025). The framework therefore represents these conditions as modifiers of consequence development, without assigning them a fixed position in the incident sequence.

Cross-organizational transmission requires specification of the relationship through which an effect travels. Malicious activity may propagate between vulnerable organizations, whereas service disruption can travel through shared providers or market relationships. Statistical loss dependence by itself cannot identify a transmission mechanism (Eling and Jung 2018; Axon et al. 2023; Kotidis and Schreft 2025). Welburn and Strong (2022) further distinguish cascading disruption, common exposure and independent failures. These distinctions require researchers to identify the connection, the transmitted effect and the outcome actually measured.

## Boundary Conditions

Evidence supporting a particular link does not automatically validate the broader process. A validated cyber-physical model may establish effects on physical operations without establishing organizational consequences (Huang et al. 2018). Blouin et al. (2024) tested a food-supply model against an actual blackout, but the hypothetical cyberattack scenario required additional assumptions. Kotidis and Schreft (2025) documented payment and liquidity disruption across connected banks without finding wider financial-system instability. The scope of a validation claim must correspond to the outcome and conditions tested.

Generalizability depends on the outcome definition, data provenance and assumptions. Erola et al. (2022) tested a probabilistic loss model against one major incident and noted missing information on controls and losses. Hassan et al. (2026) predicted a weighted severity score in a synthetic football-sector dataset; those results do not establish performance on observed attacks. The digital-port model of Liu et al. (2026) relies on expert estimates, fixed probabilities and local operating conditions, without validation against actual incidents. These constraints delimit transfer across settings and time horizons.

Table 2 summarizes the main relationships presented in the framework, the limitations of the supporting evidence, and what these findings mean for analyzing cyberattack consequences.

**Table 2. Mechanisms, boundary conditions, and inferential limits in the integrative framework.**

| Mechanism / distinction | Interpretation supported by evidence | Boundary / inferential limit | Framework implication |
| --- | --- | --- | --- |
| Functional translation | Compromise affects a required service, task, mission, or physical process, but usable alternatives can interrupt the path to functional loss (Musman and Temin 2015; Abbou et al. 2024). | A compromised asset does not necessarily produce an equivalent loss of function or enterprise impact. | Represent and validate the link from resource to function or process to consequence. |
| Amplification / attenuation | Workarounds, backups, restoration options, staffing, and coordination can change the course of particular consequences (Oliver et al. 2022; Pergande et al. 2025). | Having planned capabilities does not ensure they can be used under incident conditions. | Treat these factors as modifiers of particular links, not as universal multipliers of resilience. |
| Confidentiality / stakeholder appraisal | Consumer studies link perceived breach severity to risk and behavioral intentions, while customer and investor responses depend on different breach characteristics (Aivazpour et al. 2022; Nikkhah and Grover 2024). | These studies do not directly test whether an operational outage was absent. Customer intentions, reputation, and investor reactions are different outcomes, not interchangeable measures of severity. | Keep a separate path from data compromise and disclosure through stakeholder appraisal to stakeholder or market consequence. |
| Cross-organizational mechanisms | Systemic models distinguish operational cascades from common-cause failures (Welburn and Strong 2022). A banking incident documents provider-related payment and liquidity spillovers without technical spread to connected banks (Kotidis and Schreft 2025). | Technical spread, operational cascades, common-cause failures, and statistical loss dependence are not the same process. | Specify the relationship, what crosses it, and the measured consequence before calling an effect systemic. |
| Multidimensional consequence | Interviews document financial, operational, psychological, and reputational harms arising from incidents (Button et al. 2021). Financial models separately represent selected harms as distributions of monetary loss (Erola et al. 2022). | Combining outcomes requires assumptions and does not make the original harms naturally equivalent. | Define the consequence target and its limits before interpreting an estimate or score. |
| Recovery / adaptation | Continuity of work, technical restoration, return of functions, and later adaptation may follow different timelines (Abbou et al. 2024; Pergande et al. 2025). | Continuity is not the same as restoration, and observed adaptation does not prove better future performance. | Measure separate recovery states and timelines rather than using one recovery time. |
| Analytical task / validation | We distinguish assessment and scenario analysis from forecasting a defined future target (Zängerle and Schiereck 2023) and choosing actions under explicit objectives and constraints (Pal et al. 2024). | Validation does not transfer automatically across outcomes, populations, time horizons, or tasks. | State the target, horizon, population, available information, assumptions, decision context, and validation setting. |

*Note. Representative citations illustrate the evidence supporting each synthesis claim rather than exhaustively listing the corpus. No single study evaluates the complete framework, and observed, experimental, modeled, and qualitative evidence are interpreted according to their respective designs and validation boundaries.*

## Discussion

The central conceptual implication of this review is that enterprise cyberattack severity is an emergent organizational outcome. It cannot be inferred from the technical state alone. A process account allows apparently different findings from ransomware cases, financial-loss models and network studies to be understood in relation to the particular consequence, time horizon and organizational dependency examined (Yuryna Connolly et al. 2020; Eling et al. 2022; Kotidis and Schreft 2025).

## Theoretical Contribution

The first contribution is a mechanism of consequence translation. Existing reviews document many impact categories and measurement methods (Li et al. 2023; Liu and Babar 2026), but the reviewed evidence suggests that functional dependence, criticality and substitutability jointly shape how technical compromise becomes organizational harm. Resource dependence on a compromised asset is conditional on the function, time and available alternatives. The same technical loss can therefore generate different enterprise consequences, and equivalent operational continuity can coexist with substantially different technical states. For confidentiality incidents, the relevant mechanism can instead be stakeholder appraisal. Consumer intentions, market valuation and realized business losses must be distinguished. The conceptual implication is that enterprise harm cannot be inferred from technical severity alone; it requires a specified translation mechanism and consequence target.

The second contribution extends organizational resilience from preparedness and recovery capability to the temporal development of particular consequences. Duchek’s (2020) account of anticipation, coping and adaptation provides a theoretical basis for distinguishing formal preparedness from enacted capability. Workarounds can preserve important functions without technical restoration; restoring technology may fail to restore all business relationships or recover accumulated losses. Consequently, the relevant unit of analysis is a trajectory of consequences rather than a single recovery time. The reviewed literature also indicates that strategic effects can emerge after immediate incident response: reported breaches have been associated with subsequent reductions in innovation investment and patent activity (He et al. 2020). These associations are not proof that every breach causes long-run innovation loss, but they illustrate why operational, financial and strategic recovery require different observation horizons.

The ecosystem perspective extends this reasoning beyond the focal firm. Interdependent activities and actors (Adner 2017) create pathways for effects that differ in both mechanism and intervention. Direct operational dependence can transmit service disruption; common-cause exposure can produce simultaneous losses without transmission; redirected demand can strain unaffected organizations; and statistical loss dependence does not, by itself, identify a causal channel. The banking and hospital evidence illustrates consequences beyond the initial target (Dameff et al. 2023; Kotidis and Schreft 2025). In governance terms, these distinctions matter because redundancy, continuity coordination and diversification address different forms of dependence. The framework treats the relationship and transmitted consequence as explicit analytical objects rather than equating all correlated losses with cascading attacks.

The third contribution specifies a modular analytical architecture for consequence forecasting. Models of technical propagation, functional dependence, loss, recovery and decision support observe different parts of the process. A forecast should define the consequence target, horizon and information set at prediction time; validation should establish performance for that target, population and horizon. Decision quality requires an additional test of whether the forecast changes action under real resource constraints and objectives. This separates predictive validity from decision usefulness and explains why high accuracy on a constructed severity label cannot establish enterprise-level forecasting validity. The architecture is a design implication of the synthesis rather than an empirically validated integrated model.

## Agreements, Tensions and Contradictions

Apparent contradictions often arise because studies examine different outcomes, settings or periods. Organization size and the mode of ransomware spread were not significantly associated with severity in Yuryna Connolly et al. (2020), whereas sector and security posture were. Eling et al. (2022) report a relationship between revenue and loss that varies with loss magnitude, and Charoen and Khern-am-nuai (2025) examine variation in market reactions across periods. The evidence on resilience is similarly heterogeneous: Heath et al. (2020) model recovery decisions in oil-supply systems, while Oliver et al. (2022) document clinical continuity during an actual incident. These studies address different outcomes and should not be interpreted as competing estimates of a common effect.

Short-term market responses and longer-term financial performance also require separate interpretation (Avery 2021; Rasoulian et al. 2023). In systemic risk research, Welburn and Strong (2022) distinguish cascades through organizational dependencies from common-exposure failures. The banking incident studied by Kotidis and Schreft (2025) provides evidence of provider-related payment and liquidity disruption without technical spread to connected banks or wider financial-system instability. Conditional model behavior and observed transmission offer complementary evidence, provided their inferential boundaries are preserved.

## Methodological Implications

Methodological choices determine which links in consequence development can be observed. Graph and network models represent propagation, process models describe functional dependencies, and cyber-physical models examine changes in physical operations. Econometric studies target financial and market outcomes, while incident studies document responses and adaptation. Combining methods around the same incident could help connect these levels of analysis. Outcome validity remains critical: the predictive accuracy reported by Hassan et al. (2026) against a weighted severity score cannot establish that the score adequately represents overall organizational harm.

Forecast validation requires testing against outcomes outside the information used to develop the model. Zängerle and Schiereck (2023) forecast a later period from historical cyber-loss data but acknowledge the instability of historical patterns. Malavasi et al. (2026) found that common cyber-risk classifications did not consistently improve out-of-sample loss-distribution forecasts. Future work should examine target-specific predictive performance and transfer to other settings, then evaluate whether forecast-informed actions improve decisions. Optimization and response simulations compare actions under specified costs, objectives and constraints; their results do not establish improved decisions during observed incidents (Pal et al. 2024; Jaber et al. 2025).

## A Framework-Driven Research Agenda

The framework identifies four connected research streams: consequence translation, response and recovery over time, cross-organizational transmission, and forecast-informed decision-making. Table 3 sets out the evidence gaps, suitable designs and validation questions for each stream. The central empirical challenge is to follow the same incident across the levels at which its consequences develop.

**Table 3. Framework-driven research agenda for cyberattack consequence analysis and forecasting.**

| Research stream | Evidence gap | Priority study design | Validation / decision question |
| --- | --- | --- | --- |
| A. Consequence translation | The same incident is rarely followed across technical compromise, functional impairment, and distinct enterprise outcomes. | Study the same incidents using security records, service or process logs, workaround records, and downstream outcomes. | Which resources impair which functions, under what conditions, and when can substitutes prevent a consequence? |
| B. Response and recovery over time | Technical restoration is often measured separately from return of functions, external relationships, and later adaptation. | Follow incidents from containment through technical restoration, functional recovery, and organizational change. | Which actions preserve essential functions, and do later changes improve performance during comparable incidents? |
| C. Cross-organizational consequence | Models of dependence are more common than direct evidence of how effects move across connected organizations. | Link data across organizations, providers, dependencies, and observed spillovers. | What passes between organizations, how far do effects travel, and where do they stop? |
| D. Forecast use in decisions | Out-of-sample forecasts are limited, and forecast performance is seldom connected to decision quality. | Use temporal holdouts, calibration checks, and prospective decision tests in the intended setting. | Does the forecast predict its target reliably, and does using it improve a defined decision? |

## Modeling Consequence Translation

Consequence translation should be studied at the level of linked technical resources and organizational functions. Musman and Temin (2015) demonstrate how resource requirements and substitutes condition mission impact. Process mining can identify dependencies from recorded activities (Raptaki et al. 2025), but manual workarounds may remain invisible to event logs.

An incident-centered design could combine security records, process logs, records of manual workarounds and subsequent organizational outcomes. Time-aligned observations would allow researchers to examine whether resource compromise impairs dependent functions, under which conditions, and whether substitute processes prevent the expected consequence.

## Modeling Response and Recovery Over Time

Longitudinal research should distinguish containment, technical restoration, functional recovery and adaptation. In the supply-chain case examined by Pergande et al. (2025), ERP, network, production and external relationships recovered on different timelines, followed by organizational changes. Hospitals may also need to restore supporting systems before applications, and the transition back to digital operations may itself disrupt care (van Boven et al. 2024). Following incidents beyond technical restoration would permit examination of accumulated delays, the recovery of relationships and whether subsequent adaptation improves performance during comparable disruption.

## Modeling Cross-Organizational Consequences

Research on cross-organizational effects should link incident data to identifiable relationships among organizations. Welburn and Strong (2022) distinguish cascading disruption, common exposure and independent failures. Observed hospital and banking incidents document patient redirection and payment or liquidity disruption without technical compromise of the other affected organizations (Dameff et al. 2023; Kotidis and Schreft 2025). Time-aligned dependency data could identify the channel of transmission, the effects that pass through it and the interventions that contain disruption. Localized spillovers must be distinguished from threats to the stability of an entire system.

## Building Credible and Actionable Forecasting Systems

A forecasting study should specify its consequence target, population, prediction horizon and information set at prediction time. It should characterize uncertainty and evaluate predictions against later observations or appropriate temporal holdouts. Malavasi et al. (2026) document inconsistent improvements in future loss-distribution predictions from common cyber-risk classifications. Construct validity is a separate concern: high accuracy against the weighted severity score of Hassan et al. (2026) does not establish that the score measures enterprise harm or transfers to other settings.

A modular forecasting system could represent functional dependencies, estimate individual consequences and update their trajectories during recovery. A distinct decision component would evaluate actions against organizational priorities and constraints. Pal et al. (2024), for example, examine protection decisions under budget and resilience objectives. Future studies should identify the decision-maker, feasible actions, objectives and trade-offs, then compare forecast-informed decisions with a suitable baseline. Outcomes may include resource allocation, decision speed, robustness under uncertainty and realized organizational consequences.

## Implications for Management and Policy

For managers and policymakers, the practical question is which consequences require action, which functions are exposed and how long disruption may persist. A single overall severity score provides limited guidance on these questions. Technical information is most useful when linked to consequence targets, uncertainty and feasible decisions (Xin et al. 2026).

## Enterprise Risk and Resilience Management

Enterprise risk management should map the dependencies linking technical systems to business functions, including available substitutes and reliance on shared services. Process modeling shows how mission impact depends on resource requirements and alternative ways to perform a task (Musman and Temin 2015). Process mining can help identify dependencies, although manual work outside recorded systems may escape observation (Raptaki et al. 2025). Dependency maps should therefore be maintained as operations change.

Preparedness should also be assessed in terms of enacted capability. During a municipal ransomware incident, employees sustained some services through manual procedures and adaptation, including practices that did not always correspond to formal plans (Holmström and Große 2025).

Recovery priorities should reflect critical functions and their prerequisites. Hospitals affected by ransomware prioritized applications according to their importance for patient care and the supporting systems required for restoration (van Boven et al. 2024). Forecasts can inform such choices when the outcome, horizon and uncertainty are clear. Optimization and mission-aware response models illustrate how available actions, costs and resource constraints enter the decision (Pal et al. 2024; Jaber et al. 2025). Predictive accuracy alone cannot establish the appropriate response.

## Insurance and Systemic Risk Governance

Insurers, reinsurers and organizations dependent on shared infrastructure need to distinguish statistical loss dependence from identifiable transmission mechanisms (Eling and Jung 2018). Systemic-risk models separate cascades through organizational relationships from common exposure (Welburn and Strong 2022). The banking incident analyzed by Kotidis and Schreft (2025) illustrates provider-related payment and liquidity effects without technical spread to connected banks. These distinctions matter for concentration risk, continuity planning and capital adequacy because different forms of dependence call for different interventions.

Insurance stress tests should state assumptions about concentration, transmission, recovery, reporting delays and uncertainty. Scenario-based models can examine how these conditions affect capital requirements, but assumed propagation rates should not be presented as observed rates of interfirm cyberattack spread (Bae et al. 2026). Insurance addresses residual financial exposure after prevention, continuity and recovery measures are considered (Mukhopadhyay and Jain 2024); it cannot substitute for these capabilities. Shared data repositories, risk pools and public intervention may help address broader exposure, although their effectiveness and incentive effects require further examination (Eskandari and Tadayon 2025).

## Incident Reporting and Public Policy

Incident reporting should capture downstream consequences as well as technical compromise. Information on affected organizations and attack characteristics is often difficult to obtain (Mukhopadhyay and Jain 2024), while available datasets frequently emphasize selected endpoints such as financial loss (Malavasi et al. 2026). We propose reporting affected functions and systems, continuity measures, recovery timelines, direct and indirect losses, stakeholder and safety effects, and external dependencies where relevant. This proposal follows from the review; it is not a validated or adopted reporting standard.

More detailed incident reporting need not imply immediate public disclosure of all information. The banking incident examined by Kotidis and Schreft (2025) illustrates why regulators and affected actors may require information about dependencies beyond the focal organization. Foerderer and Schuetz (2022) examine media conditions and disclosure timing; Viancourt and Walkup (2026) found no statistically significant reporting-gap association in their reported regression models and did not find support for the hypothesized timing effect. These findings are specific to the samples, measures and event windows studied. We suggest confidential reporting arrangements for authorized parties as a possible complement to public disclosure, subject to applicable law and stakeholder needs.

## Review Limitations

The findings should be interpreted in light of several methodological limitations. The review was restricted to English-language publications and selected academic databases, which may have limited the coverage of relevant studies. Incomplete access to original screening and appraisal records, together with the absence of independent reviewer validation, limits methodological reproducibility.

The availability of incident-level data also varies across sectors, with publicly reported incidents and financial consequences potentially overrepresented (Mukhopadhyay and Jain 2024; Malavasi et al. 2026). Heterogeneity in research designs, outcome measures, and validation approaches precluded statistical pooling. Consequently, the proposed framework represents a conceptual synthesis whose relationships and predictive applicability warrant further empirical investigation.

## Conclusion

The synthesis develops a process account of enterprise cyberattack impact. Functional dependence, criticality and substitutability condition the translation of technical compromise into disruption. Stakeholder appraisal and interorganizational dependence create distinct routes to harm, including consequences beyond the initial target. Response and recovery shape the development of particular outcomes over time, and technical restoration may precede functional, stakeholder or strategic recovery.

The framework distinguishes assessment, scenario analysis, forecasting and decision support according to their evidentiary requirements. Testing the proposed relationships will require observations of the same incident across technical, functional and enterprise levels, with explicit measures of the dependencies through which consequences travel. Forecasting studies should validate the particular outcome and horizon claimed and examine whether predictions improve the organizational decisions they are intended to inform.

Review materials and availability. The accompanying verification materials comprise the 231-study bibliographic index, restricted extraction data, recomputed descriptive distributions, reference-to-study crosswalk, archive inventory and targeted source-check log. A reconciliation note records the withheld historical inclusion. These materials do not reproduce the original search logs, screening ledger, individual appraisal scores, calibration decisions or synthesis-routing files, which were unavailable for reinspection. Publisher PDFs are not included for public redistribution.

## Declaration of Generative AI Use

ChatGPT was used to assist with literature screening, evidence synthesis, descriptive analysis, and manuscript preparation.

# References

Abbou, B., Kessel, B., Ben Natan, M., Gabbay-Benziv, R., Shriki, D. D., Ophir, A., Goldschmid, N., Klein, A., Roguin, A., and Dudkiewicz, M. (2024). When all computers shut down: The clinical impact of a major cyber-attack on a general hospital. Frontiers in Digital Health, 6, 1321485. https://doi.org/10.3389/fdgth.2024.1321485

Abhishta, Joosten, R., and Nieuwenhuis, L. J. M. (2017). Analysing the impact of a DDoS attack announcement on victim stock prices. 2017 25th Euromicro International Conference on Parallel, Distributed and Network-based Processing (PDP), pp. 354–362. https://doi.org/10.1109/PDP.2017.82

Adekoya, O. A., Atlam, H. F., and Lallie, H. S. (2025). Quantifying the multidimensional impact of cyber attacks in digital financial services: A systematic literature review. Sensors, 25(14), 4345. https://doi.org/10.3390/s25144345

Adner, R. (2017). Ecosystem as structure: An actionable construct for strategy. Journal of Management, 43(1), 39-58. https://doi.org/10.1177/0149206316678451

Aivazpour, Z., Valecha, R., and Chakraborty, R. (2022). Data breaches: An empirical study of the effect of monitoring services. The DATA BASE for Advances in Information Systems, 53(4), 65–82. https://doi.org/10.1145/3571823.3571829

Alves, D., Apolinário, F., Pacheco, B., Escravana, N., and Grilo, A. (2023). Calculating business impact assessment of cyber-threats. 2023 IEEE 9th World Forum on Internet of Things (WF-IoT), pp. 1–8. https://doi.org/10.1109/WF-IoT58464.2023.10539457

Avery, A. (2021). After the disclosure: Measuring the short-term and long-term impacts of data breach disclosures on the financial performance of organizations. Information & Computer Security, 29(3), 500–525. https://doi.org/10.1108/ICS-10-2020-0161

Axon, L., Erola, A., Agrafiotis, I., Uuganbayar, G., Goldsmith, M., and Creese, S. (2023). Ransomware as a predator: Modelling the systemic risk to prey. Digital Threats: Research and Practice, 4(4), Article 55, 1–38. https://doi.org/10.1145/3579648

Bae, K., Jung, K., and Zhang, L. (2026). Systemic cyber risks and insurance regulatory capital. The Geneva Papers on Risk and Insurance - Issues and Practice. https://doi.org/10.1057/s41288-026-00394-3

Blouin, S., Herwix, A., Rivers, M., Tieman, R. J., and Denkenberger, D. C. (2024). Assessing the impact of catastrophic electricity loss on the food supply chain. International Journal of Disaster Risk Science, 15(4), 481–493. https://doi.org/10.1007/s13753-024-00574-6

Button, M., Blackbourn, D., Sugiura, L., Shepherd, D., Kapend, R., and Wang, V. (2021). From feeling like rape to a minor inconvenience: Victims' accounts of the impact of computer misuse crime in the United Kingdom. Telematics and Informatics, 64, 101675. https://doi.org/10.1016/j.tele.2021.101675

Charoen, D., and Khern-am-nuai, W. (2025). Revisiting the (disappearing) cost of data breach disclosures. Digital Policy, Regulation and Governance, 27(1), 37–55. https://doi.org/10.1108/DPRG-02-2024-0033

Chen, Y. C., Mooney, V., and Grijalva, S. (2020). Electricity grid cyber-physical security risk assessment using simulation of attack stages and physical impact. 2020 IEEE Kansas Power and Energy Conference (KPEC), pp. 1–6. https://doi.org/10.1109/KPEC47870.2020.9167679

Dameff, C., Tully, J., Chan, T. C., Castillo, E. M., Savage, S., Maysent, P., Hemmen, T. M., Clay, B. J., and Longhurst, C. A. (2023). Ransomware attack associated with disruptions at adjacent emergency departments in the US. JAMA Network Open, 6(5), e2312270. https://doi.org/10.1001/jamanetworkopen.2023.12270

Duchek, S. (2020). Organizational resilience: A capability-based conceptualization. Business Research, 13, 215-246. https://doi.org/10.1007/s40685-019-0085-7

Eling, M., and Jung, K. (2018). Copula approaches for modeling cross-sectional dependence of data breach losses. Insurance: Mathematics and Economics, 82, 167–180. https://doi.org/10.1016/j.insmatheco.2018.07.003

Eling, M., Jung, K., and Shim, J. (2022). Unraveling heterogeneity in cyber risks using quantile regressions. Insurance: Mathematics and Economics, 104, 222–242. https://doi.org/10.1016/j.insmatheco.2022.03.001

Erola, A., Agrafiotis, I., Nurse, J. R. C., Axon, L., Goldsmith, M., and Creese, S. (2022). A system to calculate cyber value-at-risk. Computers & Security, 113, 102545. https://doi.org/10.1016/j.cose.2021.102545

Eskandari, S., and Tadayon, M. H. (2025). Cyber protection gap: Challenges and remedies. 2025 29th International Computer Conference, Computer Society of Iran (CSICC), pp. 1–7. https://doi.org/10.1109/CSICC65765.2025.10967462

Foerderer, J., and Schuetz, S. W. (2022). Data breach announcements and stock market reactions: A matter of timing? Management Science, 68(10), 7298–7322. https://doi.org/10.1287/mnsc.2021.4264

Gwebu, K. L., Wang, J., and Wang, L. (2018). The role of corporate reputation and crisis response strategies in data breach management. Journal of Management Information Systems, 35(2), 683–714. https://doi.org/10.1080/07421222.2018.1451962

Hahn, A. S., Beauchaine, A. J., Maccarone, L. T., Gray, T. A., and Lois, R. S. (2025). Investigating physical consequences of cyber-attacks using a cyber-physical model of a compressor station. 2025 IEEE 7th International Conference on Trust, Privacy and Security in Intelligent Systems, and Applications (TPS-ISA), pp. 427–434. https://doi.org/10.1109/TPS-ISA67132.2025.00052

Hassan, B. M., Algarni, F., Alshamrani, R., Althbiti, A., Albalawi, A., and Ismail, A. (2026). Football cybersecurity threat severity prediction using multi-head transformer-based deep learning models. Scientific Reports, 16, 12187. https://doi.org/10.1038/s41598-026-44399-3

He, C. Z., Frost, T., and Pinsker, R. E. (2020). The impact of reported cybersecurity breaches on firm innovation. Journal of Information Systems, 34(2), 187–209. https://doi.org/10.2308/isys-18-053

He, R., Jin, Z., and Li, J. S. H. (2024). Modeling and management of cyber risk: A cross-disciplinary review. Annals of Actuarial Science, 18(2), 270-309. https://doi.org/10.1017/S1748499523000258

Heath, E. A., Mitchell, J. E., and Sharkey, T. C. (2020). Models for restoration decision making for a supply chain network after a cyber attack. Journal of Defense Modeling and Simulation, 17(1), 5–19. https://doi.org/10.1177/1548512918808410

Herttuainen, J., Kuikka, V., and Kaski, K. K. (2026). Integrating network and attack graphs for service-centric impact analysis. IEEE Access, 14, 80912–80927. https://doi.org/10.1109/ACCESS.2026.3696825

Holmström, A., and Große, C. (2025). Not all heroes wear capes: Cyber resilience of the social administration at a Swedish municipality. Risk, Hazards & Crisis in Public Policy, 16(3), e70024. https://doi.org/10.1002/rhc3.70024

Huang, K., Zhou, C., Tian, Y. C., Yang, S., and Qin, Y. (2018). Assessing the physical impact of cyberattacks on industrial cyber-physical systems. IEEE Transactions on Industrial Electronics, 65(10), 8153–8162. https://doi.org/10.1109/TIE.2018.2798605

Jaber, A., Endregard, M., Mancini, F., and Grov, G. (2025). Mission-aware cyber incident response generation using reinforcement learning. 2025 International Conference on Military Communication and Information Systems (ICMCIS), pp. 1–10. https://doi.org/10.1109/ICMCIS64378.2025.11047892

Jawad, A., and Jaskolka, J. (2023). Single and combined cyberattack impact on industrial wastewater systems. 2023 10th International Conference on Dependable Systems and Their Applications (DSA), pp. 272–281. https://doi.org/10.1109/DSA59317.2023.00040

Jayaratne, D. N. D., Lu, Q., Rakib, A., Ramli, M. A., Mepparambath, R. M., Shaikh, S. A., and Nguyen, H. N. (2026). A quantitative methodology for systemic impact assessment of cyber threats in connected vehicles. Computers & Security, 160, 104729. https://doi.org/10.1016/j.cose.2025.104729

Kamiya, S., Kang, J. K., Kim, J., Milidonis, A., and Stulz, R. M. (2021). Risk management, firm reputation, and the impact of successful cyberattacks on target firms. Journal of Financial Economics, 139(3), 719-749. https://doi.org/10.1016/j.jfineco.2019.05.019

Kotidis, A., and Schreft, S. L. (2025). The propagation of cyberattacks through the financial system: Evidence from an actual event. Journal of Finance, 80(6), 3313–3358. https://doi.org/10.1111/jofi.13475

Li, X., Allmendinger, R., Uyarra, E., and Mercer, J. (2023). Understanding and measuring the impact of cyberattacks on businesses: A systematic literature review. In N. Vajjhala and K. Strang (eds), Cybersecurity for Decision Makers. CRC Press, pp. 215–244. https://doi.org/10.1201/9781003319887-13

Liu, C., and Babar, M. A. (2026). Corporate cybersecurity risk and data breaches: A systematic review of empirical research. Australian Journal of Management, 51(1), 62-92. https://doi.org/10.1177/03128962241293658

Liu, X., Zhou, Y., and Yuen, K. F. (2026). Assessing cybersecurity resilience of digital ports using a BN-FAIR framework. Transportation Research Part D: Transport and Environment, 156, 105379. https://doi.org/10.1016/j.trd.2026.105379

Machaka, V., Figueroa-Lorenzo, S., Arrizabalaga, S., Elduayen-Echave, B., and Hernantes, J. (2025). Assessing the impact of Modbus/TCP protocol attacks on critical infrastructure: WWTP case study. Computers and Electrical Engineering, 126, 110485. https://doi.org/10.1016/j.compeleceng.2025.110485

Malavasi, M., Peters, G. W., Trück, S., Shevchenko, P. V., Jang, J., and Sofronov, G. (2026). Cyber risk taxonomies: Statistical analysis of cybersecurity risk classifications. Insurance: Mathematics and Economics, 126, 103167. https://doi.org/10.1016/j.insmatheco.2025.103167

Mott, G., Turner, S., Nurse, J. R. C., Pattnaik, N., MacColl, J., Huesch, P., and Sullivan, J. (2024). 'There was a bit of PTSD every time I walked through the office door': Ransomware harms and the factors that influence the victim organization's experience. Journal of Cybersecurity, 10(1), tyae013. https://doi.org/10.1093/cybsec/tyae013

Mukhopadhyay, A., and Jain, S. (2024). A framework for cyber-risk insurance against ransomware: A mixed-method approach. International Journal of Information Management, 74, 102724. https://doi.org/10.1016/j.ijinfomgt.2023.102724

Musman, S., and Temin, A. (2015). A cyber mission impact assessment tool. 2015 IEEE International Symposium on Technologies for Homeland Security (HST), pp. 1–7. https://doi.org/10.1109/THS.2015.7225283

Nikkhah, H. R., and Grover, V. (2024). Strategizing responses to data breaches: A multi-method study of organizational responsibility and effective communication with stakeholders. Journal of Management Information Systems, 41(4), 1042–1077. https://doi.org/10.1080/07421222.2024.2415774

Oliver, M., Pearce, A., Stillwaugh, L., and Leszczynski, K. (2022). The impact of a cyberattack at a radiation oncology department: Immediate response and future preparedness. Advances in Radiation Oncology, 7(5), 100896. https://doi.org/10.1016/j.adro.2022.100896

Page, M. J., McKenzie, J. E., Bossuyt, P. M., Boutron, I., Hoffmann, T. C., Mulrow, C. D., Shamseer, L., Tetzlaff, J. M., Akl, E. A., Brennan, S. E., et al. (2021). The PRISMA 2020 statement: An updated guideline for reporting systematic reviews. BMJ, 372, n71. https://doi.org/10.1136/bmj.n71

Pal, R., Sequeira, R. X., Zeijlmaker, S., and Siegel, M. (2024). Optimizing cyber-resilience in critical infrastructure networks. 2024 Winter Simulation Conference (WSC), pp. 774–785. https://doi.org/10.1109/WSC63780.2024.10838999

Pergande, R., Hamann-Lohmer, J., and Lasch, R. (2025). From attack to adaptation: A case study of capabilities driving digital supply chain recovery. IEEE Engineering Management Review. https://doi.org/10.1109/EMR.2025.3568586

Portela, D., Nogueira-Leite, D., Almeida, R., and Cruz-Correia, R. (2023). Economic impact of a hospital cyberattack in a national health system: Descriptive case study. JMIR Formative Research, 7(1), e41738. https://doi.org/10.2196/41738

Rajkumar, V. S., Ştefanov, A., Presekal, A., Palensky, P., and Rueda Torres, J. L. (2023). Cyber attacks on power grids: Causes and propagation of cascading failures. IEEE Access, 11, 103154–103176. https://doi.org/10.1109/ACCESS.2023.3317695

Raptaki, M., Stergiopoulos, G., and Gritzalis, D. (2025). Automated cybersecurity impact propagation across business processes using process mining techniques. International Journal of Information Security, 24(3), 129. https://doi.org/10.1007/s10207-025-01040-0

Rasoulian, S., Grégoire, Y., Legoux, R., and Sénécal, S. (2023). The effects of service crises and recovery resources on market reactions: An event study analysis on data breach announcements. Journal of Service Research, 26(1), 44–63. https://doi.org/10.1177/10946705211036944

Sampson, P., Sheehan, B., Shannon, D., Cartwright, A., Seifert, J., Cartwright, E., and Meurs, T. (2026). Bridging the gaps in cyber risk assessment: A comprehensive systematic review of standards, frameworks and quantification methods. The Geneva Papers on Risk and Insurance - Issues and Practice, 51(4), 718–755. https://doi.org/10.1057/s41288-026-00395-2

Sepúlveda Estay, D. A., Sahay, R., Barfod, M. B., and Jensen, C. D. (2020). A systematic review of cyber-resilience assessment frameworks. Computers & Security, 97, 101996. https://doi.org/10.1016/j.cose.2020.101996

Slapničar, S., and Joshi, C. (2026). The FABRICS framework: A Bayesian approach to financial quantification of cyber risk. Computers & Security, 167, 104900. https://doi.org/10.1016/j.cose.2026.104900

Swani, K., Labrecque, L., and Markos, E. (2024). Are B2B data breaches concerning? Consequences of buyer's or firm's data loss on buyer and supplier related outcomes. Industrial Marketing Management, 119, 43–61. https://doi.org/10.1016/j.indmarman.2024.03.007

Tranfield, D., Denyer, D., and Smart, P. (2003). Towards a methodology for developing evidence-informed management knowledge by means of systematic review. British Journal of Management, 14(3), 207-222. https://doi.org/10.1111/1467-8551.00375

Tsuji, D., Fujita, J., Doenhoff, J., Tamura, Y., Matsumoto, N., and Shigemoto, T. (2025). Generating resilience curves in availability and integrity through cyberattack modeling using timed colored Petri nets. SICE Journal of Control, Measurement and System Integration, 18(1), 2555075. https://doi.org/10.1080/18824889.2025.2555075

van Boven, L. S., Kusters, R. W. J., Tin, D., van Osch, F. H. M., De Cauwer, H., Ketelings, L., Rao, M. D. R., Dameff, C., and Barten, D. G. (2024). Hacking acute care: A qualitative study on the health care impacts of ransomware attacks against hospitals. Annals of Emergency Medicine, 83(1), 46–56. https://doi.org/10.1016/j.annemergmed.2023.04.025

Viancourt, P., and Walkup, B. (2026). Data breach announcements: Evaluating the content and timing of breach announcements and their effect on firm value. Information & Computer Security, 34(1), 170–186. https://doi.org/10.1108/ICS-03-2024-0059

Wang, X. R., Yan, J. J., Munyon, T. P., and Crook, T. R. (2025). Breached but not broken: How attributional information shapes shareholder reactions to firms following data breaches. Corporate Reputation Review, 28(1), 71-92. https://doi.org/10.1057/s41299-024-00179-1

Webster, J., and Watson, R. T. (2002). Analyzing the past to prepare for the future: Writing a literature review. MIS Quarterly, 26(2), xiii-xxiii. https://doi.org/10.2307/4132319

Welburn, J. W., and Strong, A. M. (2022). Systemic cyber risk and aggregate impacts. Risk Analysis, 42(8), 1606-1622. https://doi.org/10.1111/risa.13715

Xin, T., He, Y., Zamani, E. D., Evans, M., and Luo, C. (2026). A cyber risk economics model for organization-wide risk management (CYREM-ORM). Computers & Security, 165, 104873. https://doi.org/10.1016/j.cose.2026.104873

Yuryna Connolly, L., Wall, D. S., Lang, M., and Oddson, B. (2020). An empirical study of ransomware attacks on organizations: An assessment of severity and salient factors affecting vulnerability. Journal of Cybersecurity, 6(1), tyaa023. https://doi.org/10.1093/cybsec/tyaa023

Zängerle, D., and Schiereck, D. (2023). Modelling and predicting enterprise-level cyber risks in the context of sparse data availability. The Geneva Papers on Risk and Insurance - Issues and Practice, 48(2), 434-462. https://doi.org/10.1057/s41288-022-00282-6